\documentclass[journal]{IEEEtran}
\usepackage{graphicx,amsmath,amssymb,url}
\usepackage{newtxtext,newtxmath}
\usepackage{siunitx}
\newcommand{\sopbits}{2176}     
\newcommand{\rateredux}{1088}   
\newcommand{\nyq}{7.63}         
\newcommand{\readout}{15.26}    

\begin{document}
\bstctlcite{IEEEexample:BSTcontrol}
\title{Phase-Quadrant Tracking: Transmission- and Storage-Efficient
Acoustic Sensing over Coherent Optical Transceivers}

\author{Max~Brenner,~\IEEEmembership{Student Member,~Optica},
    Alice~V.~Drozdov,~\IEEEmembership{Student Member,~Optica},
    Mikael~Mazur,~\IEEEmembership{Senior Member,~IEEE, Fellow,~Optica},
    and~Mitchell~A.~Cox$^{*}$,~\IEEEmembership{Senior Member,~IEEE, Member,~Optica}%
    \thanks{Manuscript submitted November 6, 2026.}%
    \thanks{M.~Brenner, A.~V.~Drozdov, and M.~A.~Cox are with the University of the Witwatersrand, Johannesburg, 1 Jan Smuts Avenue, Johannesburg, 2050, South Africa (e-mail: 2108438@students.wits.ac.za; 1370992@students.wits.ac.za; Mitchell.Cox@wits.ac.za).}%
    \thanks{M.~Mazur is with Nokia Bell Labs, 600 Mountain Avenue, Murray Hill, NJ 07974, USA (e-mail: mikael.mazur@nokia-bell-labs.com).}%
    \thanks{$^{*}$Corresponding author: M.~A.~Cox (e-mail: Mitchell.Cox@wits.ac.za).}%
    \thanks{This work has been submitted to the IEEE for possible publication. Copyright may be transferred without notice, after which this version may no longer be accessible.}%
}
\markboth{}{}%

\maketitle

\begin{abstract}
Acoustic sensing using data extracted from the digital signal processing of coherent optical transceivers requires no added hardware, dark fiber, or dedicated interrogators. Prior work recovers sound from the state of polarization, tracked by the adaptive equalizer, and from carrier-phase estimation. Logging these channels at full resolution produces large volumes of data, undermining the low cost that makes the technique attractive. This paper introduces carrier-phase-quadrant tracking, a 2-bit quadrant index of the recovered carrier phase, as the acoustic readout. On a laboratory field-programmable gate array-based coherent transceiver with a \SI{20}{m} self-homodyne link, three independent experiments show that this single-quadrant channel matches full-resolution phase in detection performance up to the readout Nyquist limit, at a small fraction of the data cost of either the phase or the polarization channel. We characterize the channel, locate its sensitivity knee and its saturation regime, and identify the mechanism that allows two bits to suffice. The acoustic perturbation is far too small to drive the phase across a quadrant boundary directly. Instead, it modulates the probability of noise-induced boundary crossings, and the decimated readout extracts that timing bias as an amplitude. A first-principles simulation scaled by measured quantities reproduces this behavior, predicting both the recovery of the signal and its rejection by a hysteresis-based double-quadrant variant. The result is a presence-and-frequency tone detector that is close to free on a coherent link, both in data and in hardware.
\end{abstract}


\section{Introduction}\label{sec:intro}
\IEEEPARstart{T}{o} a communications engineer, the environmental
sensitivity of optical fiber is a nuisance. Temperature, strain, and
vibration continually perturb the phase and polarization of the guided
light, and coherent receivers devote dedicated DSP stages to undoing the
damage. That same sensitivity, however, makes the global fiber network a
ready-made sensor array, and the compensation mechanism an existing readout \cite{ip_using_2022}. Reusing deployed fiber for sensing offers
environmental awareness in town-, city- and ocean-scale networks, with neither the cost nor the added disturbance of installing new fiber
\cite{ip_using_2022}.

The gold standard for fiber-optic acoustic sensing is distributed
acoustic sensing (DAS), which interrogates Rayleigh backscatter to detect and localize vibro-acoustic events with meter-scale resolution along tens of kilometers of fiber, over a bandwidth extending well into the ultrasonic range \cite{he_optical_2021,masoudi_contributed_2016}. These capabilities come at a cost. DAS requires dedicated expensive interrogators, a dark (non-traffic-carrying) fiber, and, in conventional systems, a range of order \SI{100}{km} set by backscatter attenuation and incompatibility with in-line amplifiers \cite{pellegrini_overview_2025}. These factors restrict the use of DAS on live telecommunications infrastructure.

The compensation machinery within coherent receivers offers a lower-cost alternative. The adaptive equalizer and carrier-phase estimation (CPE) stages continuously track the state of polarization (SOP) and carrier phase of the incoming light, two properties directly perturbed by acoustic interference. Logging these already-computed quantities turns a transceiver carrying live traffic into an acoustic sensor with no added optical hardware, dark fiber, or range limit beyond the communications link itself. Previous work has used this approach to sense geophysical phenomena across a \SI{10}{mHz}--\SI{1}{kHz} band over a \SI{6400}{km} submarine cable in loop-back (\SI{12800}{km} light path) \cite{mazur_transoceanic_2022}, and to detect the polarization transients preceding a cable break in a \SI{524}{km} live aerial fiber network \cite{mazur_real-time_2023}. Its chief limitation is the absence of spatial resolution, as the recovered channels are integrated across the entire link.

The two channels, SOP and carrier phase, have been compared almost exclusively at sub-kHz frequencies. Over a deployed \SI{32}{km} metropolitan link, the SOP was found to be more resilient to urban background noise at vibration frequencies of order \SI{15}{Hz}, while the phase required an ultra-narrow linewidth laser to remain viable \cite{andrenacci_comparison_2024}. This reflects a general challenge of CPE-based sensing. While polarization is immune to laser phase noise \cite{mecozzi_polarization_2021}, the logged phase carries the combined phase and frequency noise of the lasers, against which the acoustic signal must compete. This is why published phase-channel demonstrations have relied on loop-back configurations \cite{mazur_transoceanic_2022} or ultra-narrow linewidth lasers \cite{andrenacci_comparison_2024}. 

The above demonstrations operated at readout rates of order \SI{1}{kS/s}, while the human audible band (\SI{20}{Hz}--\SI{20}{kHz}) remains largely unexplored for DSP-channel sensing. The nearest work sensing low-kHz frequencies operates an integrated coherent transceiver as a correlation-OTDR interrogator
\cite{sandmann_acoustic_2023}. It transmits dedicated probe sequences and analyzes the backscatter, rather than passively reusing the DSP of an unmodified data link. It detects tones up to \SI{1.75}{kHz}, bounded by its probe repetition rate. Both the DAS and interrogator-mode results show that neither the fiber nor the transceiver hardware prevents detection of kHz-range acoustic tones. However, the performance of a live link's DSP channels at these frequencies has not been tested.

Two problems stand in the way. The first is the cost of reading out the data. Capturing SOP at full fidelity means streaming the entire equalizer tap set (complex taps across four branches at 32 bits per sample), and even a single polarization's raw phase costs a full-resolution 32-bit word per sample. A tone detector needs only the Nyquist rate of the acoustic band, orders of magnitude below the transceiver's internal clocks. The second is that the sensitivity and bandwidth of DSP-channel sensing in the acoustic range are unknown, so it is not clear what a cheaper readout would need to deliver. This paper therefore asks how little data is required, and over what range of frequency and level that reduction holds.

Carrier-phase-quadrant tracking, a 2-bit quadrant index of the recovered carrier phase, is introduced as an efficient acoustic readout. At 2 bits per sample, it is \rateredux$\times$ lighter than a full SOP tap snapshot and $16\times$ lighter than raw phase. Across three independent experiments on a laboratory FPGA-based coherent transceiver over \SI{20}{m} of single-mode fiber, it matches full-resolution phase detection up to the readout Nyquist limit. Its response has a knee near \SI{57}{dB} sound pressure level (SPL) and reaches 50\% detection at \SIrange{66}{68}{dB}\,SPL. 

The mechanism underlying this equivalence is a noise-dithered quantization. The acoustic perturbation is far too small to carry the phase across a quadrant boundary. Instead, it modulates the probability
of noise-induced quadrant transitions, and the decimation stage extracts that timing bias as an amplitude variation. A first-principles simulation, scaled by measured quantities, reproduces this behavior, predicting both the recovery of the signal and the signal rejection observed in a hysteresis-based double-quadrant tracker. Detection throughout is scored as separation above a matched null measured from silence in the same recording.  

\section{Background}\label{sec:bg}

\subsection{Acoustic modulation of the state of polarization}\label{sec:sop}
An ideal single-mode fiber is circularly symmetric and isotropic, but real fibers are birefringent: the two orthogonal polarization modes see slightly different refractive indices $n_x$ and $n_y$, with modal
birefringence,
\begin{equation}
B=|n_x-n_y|.
\end{equation}
Over a length $L$, this birefringence imposes a differential phase (retardance) between the two modes of
\begin{equation}
\Delta\psi=\frac{2\pi B L}{\lambda_0},
\end{equation}
where $\lambda_0$ is the vacuum wavelength. This retardance, together with the orientation of the local birefringence axes, sets the output state of polarization (SOP) \cite{sakai_birefringence_1981}.

Birefringence is partly intrinsic, due to core ellipticity and frozen-in stress from manufacture, and partly induced by external load through the elasto-optic effect. The induced part is the sensing mechanism. A mechanical load with an \emph{asymmetric} transverse component deforms the core, raising the index seen by one polarization axis relative to the other, modulating $B$ and the axis orientation \cite{sakai_birefringence_1981}. A purely hydrostatic
(radially symmetric) pressure induces no birefringence to first order in an ideal circular fiber. In real fiber, however, symmetric strain scales the pre-existing random birefringence multiplicatively. This means that in standard single-mode fiber, the change in relative retardance equals the relative change of the optical path length (OPL), and that symmetric loading modulates the SOP as well \cite{mecozzi_polarization_2021}. Both asymmetric transverse loading and symmetric scaling of existing birefringence are available
to the air-coupled loading used here. An impinging acoustic wave therefore modulates the local retardance at the acoustic frequency, and the receiver observes the accumulated effect.

The output SOP is set by the concatenated Jones matrix of the whole link, so SOP perturbations are cumulative along the fiber. The SOP is quantified by the Stokes parameters $(S_0,S_1,S_2,S_3)$
\cite{collett2005}. The
normalized parameters $(S_1,S_2,S_3)/S_0$ locate the SOP as a point on
the Poincar\'e sphere, and an acoustic perturbation oscillates this point at the acoustic frequency.

\subsection{Acoustic modulation of the carrier phase}\label{sec:cpe}
The static carrier phase accumulated over a fiber of length $L$ and
refractive index $n$ is proportional to the OPL, $nL$ \cite{saleh1991fundamentals}:
\begin{equation}
\varphi=\frac{2\pi}{\lambda_0}\,nL,
\end{equation}
so a perturbation modulates the phase through both factors,
\begin{equation}
\Delta\varphi=\frac{2\pi}{\lambda_0}\,\Delta(nL)
             =\frac{2\pi}{\lambda_0}\left(L\,\Delta n+n\,\Delta L\right).
\end{equation}
An acoustic pressure field strains the fiber, changing $L$ directly and $n$ through the strain-optic (elasto-optic) effect. The resulting phase change is linear in the applied strain, with a coefficient set by the
strain-optic constants of fused silica \cite{hocker_fiber-optic_1979}.
The carrier-phase channel responds to \emph{symmetric} loading, since symmetric strain modulates the optical path length of both polarization modes together. Sec.~\ref{sec:sop} showed that the same strain also modulates the SOP, by scaling the fiber's pre-existing birefringence \cite{mecozzi_polarization_2021}. The two channels are
therefore driven by a common perturbation but differ in readout and noise, which is the comparison this paper makes. A sound wave at acoustic frequency $f_a$ imposes a phase modulation at $f_a$ whose depth follows the incident sound pressure, for frequencies well below the fiber's mechanical resonances.

\subsection{Extracting the channels from the transceiver DSP}\label{sec:dsp}
\begin{figure}[t]\centering
  \includegraphics[width = \linewidth]{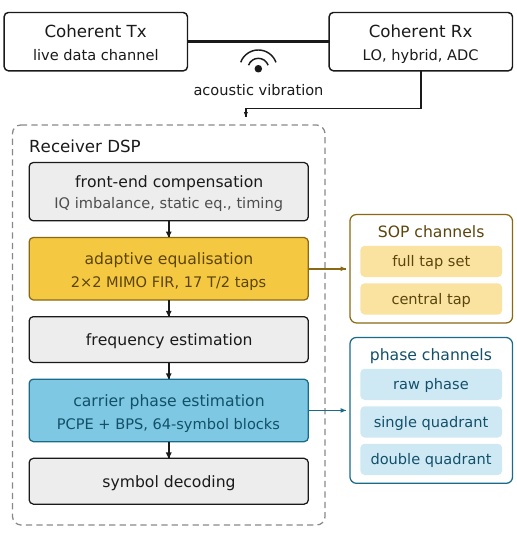}
  \caption{Extraction of the SOP and carrier-phase channels from the coherent receiver \cite{faruk_digital_2017}.}
  \label{fig:dsp} 
  
\end{figure}

Both channels are recovered from standard blocks of the coherent
receiver DSP (Fig.~\ref{fig:dsp}), with no sensing-specific hardware.

The SOP is recovered via the receiver's $2\times2$ MIMO FIR equalizer (17 $T/2$-spaced taps per branch), which, updated by a pilot-aided constant-modulus algorithm (CMA), converges to the inverse of the channel's polarization transfer (Jones) matrix,
\begin{equation}
\begin{bmatrix} y_H\\ y_V\end{bmatrix}=
\begin{bmatrix}\mathbf{w}_{HH}^{T} & \mathbf{w}_{VH}^{T}\\[2pt]
\mathbf{w}_{HV}^{T} & \mathbf{w}_{VV}^{T}\end{bmatrix}
\begin{bmatrix} x_H\\ x_V\end{bmatrix},
\end{equation}
where $x_H,x_V$ are the received signals on the two orthogonal
polarizations, $y_H,y_V$ the equalized outputs, and $\mathbf{w}_{ij}$ is the tap vector mapping input $i$ to output $j$. The real-time DSP implementation is similar to~\cite{mazur_transoceanic_2022,mazur_real-time_2023}. Because the data channel is narrowband and the short fiber has
negligible polarization-mode dispersion (PMD), the Jones matrix is essentially constant across the signal band, so a single SOP describes the whole channel. We therefore use the DC ($f=0$) response of the equalizer, $W_{ij}(0)=\sum_k w_{ij,k}$, the sum of each tap vector. Treating the DC coefficients of one row, $W_{HH}(0)$ and $W_{VH}(0)$, as a Jones vector, the Stokes parameters follow as \cite{zhan_optical_2021}
\begin{align}
S_0&=|W_{HH}(0)|^{2}+|W_{VH}(0)|^{2},\\
S_1&=\frac{|W_{HH}(0)|^{2}-|W_{VH}(0)|^{2}}{S_0},\\
S_2&=\frac{2\,|W_{HH}(0)||W_{VH}(0)|\cos\Delta\phi}{S_0},\\
S_3&=\frac{2\,|W_{HH}(0)||W_{VH}(0)|\sin\Delta\phi}{S_0},
\end{align}
with $\Delta\phi=\arg\!\left(W_{HH}(0)\,W_{VH}^{*}(0)\right)$. The ``full SOP'' channel of Table~\ref{tab:cost} therefore logs the complete tap set (4 branches $\times$ 17 taps) and forms the DC sum off-fabric (on the CPU, not the FPGA logic). An important remark here is that during the CMA update, each polarization is treated independently~\cite{faruk_digital_2017}. As a result, a random phase can be present between the two rows of the Jones matrix. This should be accounted for when using more complex SOP or phase extraction schemes. The equalizer affects the input to downstream blocks including the CPE, so the phase channels analyzed here are specific to this configuration.

Post-equalization, the carrier phase is recovered by a dual-stage carrier phase estimation algorithm \cite{borjeson_energy-efficient_2021} with 64-symbol block averaging. Its
per-polarization tracked phase, read from the tracking registers,
forms the raw-phase channel from which the quadrant trackers of
Sec.~\ref{sec:quad} are derived.

\subsection{Phase-quadrant tracking}\label{sec:quad}
The single-quadrant tracker logs the magnitude of the unwrapped quadrant number,
\begin{equation}
Q=\left|\,\mathrm{round}\!\left(\frac{\varphi-\varphi_\mathrm{ref}}{\pi/2}\right)\right|,
\end{equation}
where $\varphi_\mathrm{ref}$ is a fixed reference phase at which $Q=0$, in place of the full-resolution phase. The register steps by one each time the carrier phase crosses a $\pi/2$ quadrant boundary and does not wrap after 3, so larger values occasionally occur (0.1--1\% of samples in these recordings). Clipping the register to 0--3 changes the separations by at most 0.06\,dB, so two bits per logged sample suffice. Its output is therefore a staircase that changes value only at the instants the phase crosses a quadrant boundary. All of the acoustic information is carried by the timing of these crossings and not by any amplitude within a quadrant. The double-quadrant tracker observes the same crossings but
does not report each immediately: it commits an output step only after two consecutive slips in the same direction. It updates roughly half as often and rejects isolated noise slips.

Such slips arise when the phase rests near a quadrant boundary, where small measurement jitter repeatedly hops it across the line and back, producing crossings that alternate in direction ($+1,-1,+1,-1,\dots$). The single-quadrant tracker reports every one, so a phase loitering at a boundary emits a burst of toggling noise. To the double-quadrant tracker, these alternating slips never satisfy the two-consecutive-same-direction condition and are discarded,
whereas genuine phase motion (the slow drift carrying the operating point through a boundary), or a tone excursion large enough to keep going, produces two crossings in the same direction and passes through.
Whether the delivered tones ever reach that regime is a measurable question, answered in Sec.~\ref{sec:res-sim}.
The register is updated at the internal clock rate and sampled once per readout block (Sec.~\ref{sec:constraints}).
For comparison throughout, the \emph{raw-phase} baseline is the full-resolution CPE output logged as a 32-bit integer, roughly two orders of magnitude finer in phase resolution than the four-level
quadrant tracker. Table~\ref{tab:cost} lists the data cost of each channel, which motivates the rest of the paper.

\begin{table*}[!t]\centering
\caption{Readout cost per channel at
$f_s = \SI{125}{MHz}/2^{13} \approx \readout$~kS/s. Rates are
$\text{bits}\times f_s$ in SI Mbps ($10^6$\,bit/s); storage is one hour at
that rate in GiB ($1\,\text{GiB}=1024^3$ bytes). The tracked-phase register is 32 bits because it accumulates unwrapped phase over a range of many radians, though its angular resolution is 100 counts per $\pi/2$ quadrant.}\label{tab:cost}
\begin{tabular}{lcccc}
\hline
Channel & Bits/sample & Tx rate & Storage/hour & Reduction\\
        &             & (Mbps)  & (GiB)        & vs full SOP\\
\hline
Full SOP taps (4 branches $\times$ 17 taps $\times$ 32\,bits) & \sopbits & 33.20 & 13.92 & $1\times$\\
Raw phase, one polarization (32\,bits)                         & 32   & 0.49 & 0.20 & $68\times$\\
Single-quadrant tracker (2\,bits)                              & 2    & 0.031 & 0.013& $\rateredux\times$\\
Double-quadrant tracker (2\,bits)                              & 2    & 0.031 & 0.013& $\rateredux\times$\\
\hline
\end{tabular}
\end{table*}

\section{Experimental Setup}\label{sec:setup}

\begin{figure}[!t]\centering
  \includegraphics[width=\columnwidth]{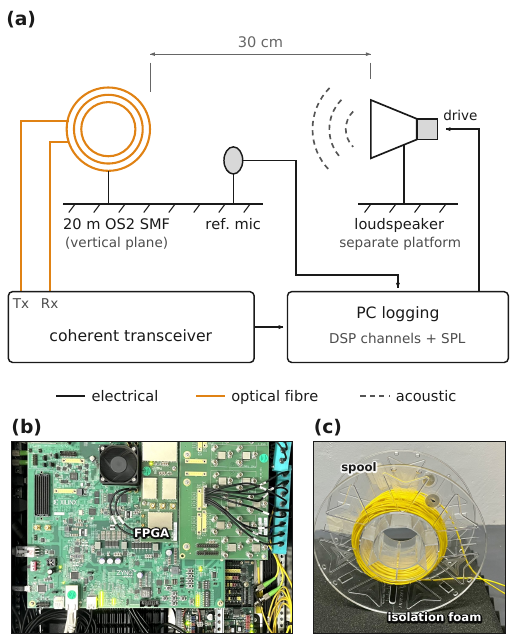}
\caption{Experimental setup. (a) Schematic: a \SI{20}{m} single-mode fiber (SMF) spool, held in the vertical plane, with a loudspeaker on a separate platform \SI{30}{cm} away. The reference microphone sits beside the spool, at the same standoff from the speaker, and is logged alongside the transceiver's DSP channels. (b) The Xilinx Zynq UltraScale+ RFSoC ZCU208 board carrying the coherent transceiver.
(c) The fiber spool on its isolation foam.}\label{fig:setup}
\vspace{-6pt}
\end{figure}

The setup consists of two parts: the coherent transceiver itself, and the fiber link with the acoustic environment in which it is excited (Fig.~\ref{fig:setup} (a)). The transceiver (Fig.~\ref{fig:setup} (b)) is connected to a \SI{20}{m}
spool of telecommunications-grade OS2 single-mode fiber, with the spool axis horizontal so that the coil hangs in the vertical plane (Fig.~\ref{fig:setup} (c)). A speaker,
mounted on a separate platform \SI{30}{cm} from the spool to reduce mechanical coupling, delivers the acoustic stimulus through the air. A Shure MV7 microphone beside the fiber provides a relative SPL reference. SPL levels are internally consistent but not absolute since they carry an unquantified constant offset. Speaker drive maps to the measured microphone SPL linearly, with a coefficient of determination $R^2 = 0.996$ from the quiet-room floor near \SI{25}{dB}\,SPL to the speaker maximum near \SI{85}{dB}\,SPL. The mapping compensates the frequency responses of both devices.

\subsection{Transceiver and internal data paths}\label{sec:transceiver}

The transceiver is built on a Xilinx Zynq UltraScale+ RFSoC ZCU208, with a \SI{125}{\mega\hertz} DSP clock processing 8 symbols per cycle (\SI{1}{GBd}), and  \SI{2}{GS/s} 8-bit converters. A single tunable external cavity laser (Pure Photonics PPCL550) at \SI{1550}{\nano\meter} with a \SI{10}{\kilo\hertz} typical linewidth serves as both transmit source and local oscillator, making the link self-homodyne. The modulation format is QPSK, though the format is incidental, as only the DSP channel behavior, not the recovered data, is of interest here.

The location of each computation affects the data budget. The quadrant trackers run in the FPGA fabric alongside the CPE, at the internal clock rate. The SOP channel requires the inverse-Jones calculation on the equalizer tap set, performed off-fabric, so the tap snapshots must cross the FPGA-to-CPU bridge, and every logged channel must then cross the Ethernet link to the analysis PC. The Stokes computation could equally run on-fabric, but would still require outputting at least three numbers per sample. These two bridges limit the data rate of the system and set the readout rate used here. They also favor a readout as light as the 2-bit quadrant index, since a shorter word per sample allows a higher sampling rate across an interface of fixed capacity.
Importantly, following the previous discussion in Sec.~\ref{sec:dsp}, we here extract the 2-bit quadrant index for each polarization independently. Using joint processing of both polarizations can improve SNR and reduce data output. This approach scales further for space-division multiplexing systems using joint DSP \cite{lundberg_phase-coherent_2020}.  

\subsection{Constraints}\label{sec:constraints}
\begin{itemize}
\item \textbf{Readout decimation.} All channels are logged at
      $f_s = \SI{125}{MHz}/2^{13}\approx\readout$~kS/s (Nyquist
      \nyq~kHz), a deliberate constraint set by the bridge limits above.
\item \textbf{Self-homodyne.}
A single laser serves both arms, so no
  frequency offset estimation is needed, as it would be for intradyne
  operation \cite{ip_using_2022}, and most linewidth contributions cancel. The phase channel is
      nonetheless viable only as the CPE residual
      (Sec.~\ref{sec:res-sim}).
\item \textbf{Short fiber.} The \SI{20}{m} spool exceeds the
      polarization beat length, $L_B=\lambda/B\approx\SI{15.5}{m}$ for
      $B\approx10^{-7}$ \cite{galtarossa_measurements_2000}, so the SOP channel is exercised, while remaining short enough not to accumulate significant link phase noise.
     \item \textbf{Readout path.} The quadrant register is updated every \SI{125}{MHz} cycle and read every $2^{13}$ cycles via a four-stage Block-RAM buffer.

\item \textbf{Air-coupled, non-hydrostatic} lateral loading.

\end{itemize}

\subsection{Tracker simulator}\label{sec:simtrack}A first-principles model validates the quadrant tracker mechanisms (Sec.~\ref{sec:res-sim}). The simulated carrier phase is constructed directly from physical parameters:
\begin{equation}
\varphi(t) = \varphi_0 + A \sin(2\pi f_a t) + n(t)
\end{equation}with $\varphi_0$ the static operating point, $A$ the acoustic tone amplitude, $f_a$ the acoustic frequency, and $n(t)$ the white Gaussian measurement jitter. Because the logged phase is the CPE residual, we omit the laser's random walk from $n(t)$; retaining it masks the signal entirely (Sec.~\ref{sec:res-sim}). The trackers are applied to $\varphi(t)$ at the logging rate. Raising the internal rate to the full \SI{125}{MHz} clock changes the fitted knee by less than \SI{1}{dB}, comparable to the model's seed-to-seed scatter, so detection curves do not depend on this choice. This is a consequence of the noise, not the trackers. With one laser serving both arms over a short fiber, laser phase and frequency noise are suppressed (Sec.~\ref{sec:setup}), so the phase the trackers see contains only slow, acoustic-band motion, and sampling it faster adds no information. A link dominated by broadband laser noise may behave differently.

The model is scaled by measurements instead of being fitted to them. The tone amplitude $A$ comes from the measured raw-phase excursion, and the variance of $n(t)$ from the measured noise floor. Only the coupling is fitted: its spread between trials and between steps, which sets how steeply the detection curve rises through the knee. Simulated and measured data are scored by the same pipeline.

\section{Methodology}\label{sec:method}
Three configurations characterize the channels: a single-tone benchmark, a frequency sweep, and a volume sweep. All three are scored by the detection metric defined after the protocol.

First, a single-tone benchmark recorded a continuous \SI{1350}{Hz} tone at \SI{79.9}{dB}\,SPL, evaluating the channels close to maximum speaker drive without distortion. This frequency lies mid-band, in a flat region of the electro-acoustic response, and clear of the mechanical resonances observed at integer kilohertz multiples.
Second, a frequency sweep establishes broadband capability. Sine tones are stepped from \SI{100}{Hz} to \SI{7.5}{kHz} in \SI{100}{Hz} increments at maximum speaker drive (delivered \SIrange{70}{84}{dB}\,SPL). Each tone is a 1-second burst, of which the central \SI{0.6}{s} is scored, the remainder discarded to avoid transients.
Finally, a volume sweep establishes channel sensitivity. The \SI{1350}{Hz} tone is stepped in \SI{0.5}{dB} increments, two seconds per step, spanning \SIrange{25}{78}{dB}\,SPL across eight trials. The central \SI{1.6}{s} is scored, with sensitivity being the delivered SPL at which the pooled detection rate crosses \SI{50}{\percent}.

Classic peak-over-median scoring proved unusable on these recordings. Declaring a detection wherever the tone exceeded its local floor by \SI{6}{\decibel} gave false-alarm rates of \SIrange{55}{92}{\percent}, reporting strong \SI{1350}{Hz} tones during silence.
The cause is statistical. Periodogram noise bins are exponentially distributed, so the largest of $n$ bins exceeds the median by $10\log_{10}(H_n/\ln 2)$ on noise alone, where $H_n$ is the $n$th harmonic number. The $\pm\SI{15}{Hz}$ search spans $n\approx21$ independent bins in the volume sweep and $n\approx12$ in the frequency sweep, giving 7.2 and \SI{6.5}{dB}, both above the \SI{6}{dB} threshold.

Instead, every logged channel (raw phase, the two quadrant trackers, and the Stokes parameters) is scored identically, each treated as a real-valued time series sampled at $f_s$ and reduced to a single \emph{score} per window. We estimate the power spectral density, integrate the power within \SI{\pm3}{Hz} of the tone frequency $f_0$, and divide by the mean power per bin over the surrounding band $f_0(1\pm0.4)$. A guard region about $f_0$ is excluded from the floor so the tone cannot contaminate its own reference, and frequencies below \SI{30}{Hz} are omitted to reject slow laser drift. Integrating a fixed band, instead of searching for a maximum, removes the extreme-value behavior.

We compute the identical score on silent intervals of the same recording
to form a \emph{matched null}. Speaker-off recordings justify this baseline: across three sessions, the phase floor is flat above roughly \SI{100}{Hz}, with in-band RMS phase of 0.28--0.75\,rad depending on session and RMS SOP rotation near 0.3\,rad. Even in silence, the unwrapped phase wanders 5--15\,rad per \SI{30}{s}, the slow drift that carries the operating point across quadrant boundaries (Sec.~\ref{sec:res-sim}). Defining the mean and standard deviation of the null scores as $\mu_{\mathrm{null}}$ and $\sigma_{\mathrm{null}}$, we
report
\begin{equation}
\mathrm{sep}=\mathrm{score}-\mu_{\mathrm{null}},\qquad
z=\frac{\mathrm{sep}}{\sigma_{\mathrm{null}}},
\end{equation}
declaring a detection when $z>3$. Each trial draws its null from its own quiet steps, where $\mu_{\mathrm{null}}$ stays within \SI{\pm0.5}{dB} of zero and $\sigma_{\mathrm{null}}$ spans 1.1 to \SI{2.6}{dB}.

\section{Results}\label{sec:results}

\subsection{Single-tone benchmark}\label{sec:res-anchor}
Table~\ref{tab:anchor} reports the detection statistics for a continuous
1350\,Hz tone at 79.9\,dB\,SPL, scored against an in-session null
(24\,s of silence at identical DSP settings; approximately 56 matched null segments per channel). The null mean sits at $-0.4$ to $+0.5$\,dB for
every channel, confirming that the metric of Sec.~\ref{sec:method}
returns zero on silence by construction, with a null standard deviation
of 1.1--1.4\,dB.

Raw phase and the 2-bit single-quadrant channel are nearly identical, with separations of 15.9 and 16.3\,dB respectively, at 13.2 and 14.5 standard deviations above the null, with identical in-band power fractions (0.152 versus 0.153). The double-quadrant channel is a null result (separation 0.5\,dB, $z=0.4$): its output on the tone is indistinguishable from its output on silence. The SOP channels detect weakly, at $z=1.9$ and $2.7$ for $S_2$ and $S_3$, well below the carrier-phase channels in significance. $S_1$ did not respond.
\vspace{-6pt}

\begin{table}[!t]\centering
\caption{Single-tone benchmark: 1350\,Hz at 79.9\,dB\,SPL,
scored against an in-session matched null (Sec.~\ref{sec:method}).}
\label{tab:anchor}
\begin{tabular}{lccc}
\hline
Channel & Sep. (dB) & $z$ ($\sigma$) & In-band power frac.\\
\hline
Raw phase (32\,bits)        & 15.9 & 13.2 & 0.152\\
Single quadrant (2\,bits)   & 16.3 & 14.5 & 0.153\\
Double quadrant (2\,bits)   & 0.5  & 0.4  & 0.005\\
SOP $S_3$       & 3.6  & 2.7  & 0.017\\
SOP $S_2$       & 2.5  & 1.9  & 0.013\\
\hline
\end{tabular}
\end{table}

\subsection{Frequency response}\label{sec:res-freq}
\begin{figure}[!t]\centering
  \includegraphics[width= \columnwidth]{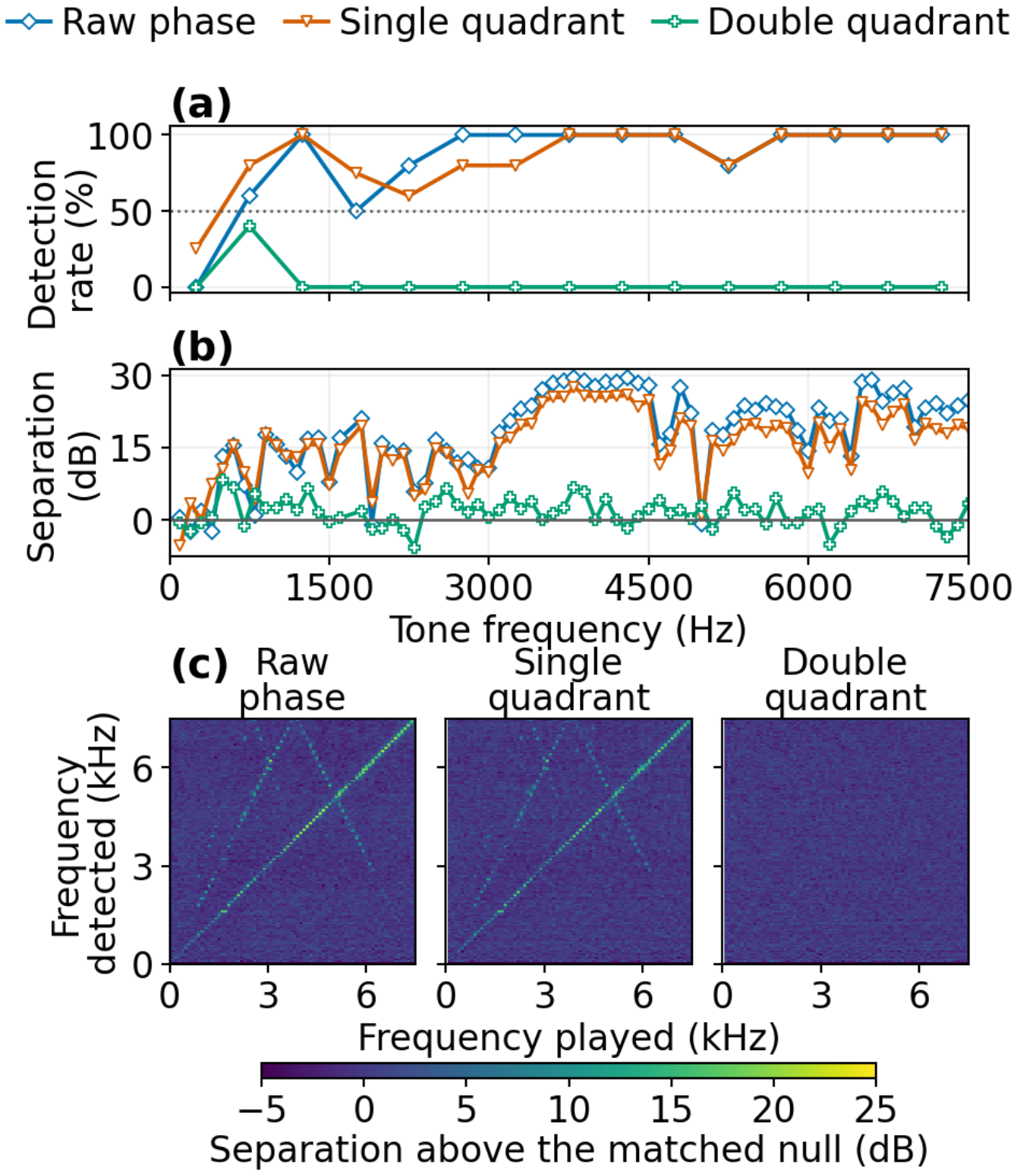}
 \caption{Frequency sweep, 100\,Hz--7.5\,kHz. (a) Detection rate against a  $z>3$ threshold (50\% reference dotted). (b) Separation above the matched null. (c) Stimulus--response matrices: separation above the matched null at
 each detected frequency for every tone played.}
  \label{fig:freqresp}
\end{figure}

Table~\ref{tab:perf} and Fig.~\ref{fig:freqresp} report the frequency sweep. Raw phase and the single-quadrant channel detect across the full band up to the readout Nyquist, with median separations of 21.0 and 18.5\,dB, detection rates ($z>3$) of 84\% and 87\%, and the highest detected tones at 7.5 and 7.4\,kHz. Separation persists up to the readout Nyquist. The double-quadrant channel confirms its single-tone null result across the band (median separation 1.8\,dB, 5\%
detection), and the SOP channels remain weaker in
significance than the carrier-phase channels ($S_3$: 6.0\,dB, 37\%;
$S_2$: 4.0\,dB, 11\%). Fig.~\ref{fig:freqresp}(b) shows the separation
underlying these medians tone by tone.

Two checks support these figures. First, although the benchmark and sweep differ in configuration and spectral resolution, once corrected for noise bandwidth and delivered level, the benchmark predicts the sweep result to within 2.3\,dB, with the phase-channel ordering unchanged. Second, regressing
separation against delivered SPL within the sweep yields slopes of
$+0.08$ (raw), $-0.09$ (single quadrant) and $-0.17$ (SOP $S_3$)\,dB/dB,
all with $|r|\le0.15$. Each channel's separation is saturated over the 70--84\,dB range of this sweep, so the measured response reflects the channels, not the delivered level. The stimulus--response matrices of Fig.~\ref{fig:freqresp}(c) confirm that detected energy lies on the
driven frequency, with faint off-diagonal features at harmonic
distortion products and their aliases about the readout Nyquist. Acoustic reference recordings are $>$ \SI{20}{dB} cleaner than fiber harmonics, indicating that these products arise during coupling and transduction and not at the source. 

\begin{table}[!t]\centering
\caption{Frequency-sweep performance (75 tones, 100\,Hz--7.5\,kHz,
median 79\,dB SPL, mic-gated). Sep.\ and $z$ are sweep medians; det.\ is the fraction of tones with $z>3$. Reduction
is the exact bit-rate ratio of Table~\ref{tab:cost}.}
\label{tab:perf}
\footnotesize
\begin{tabular}{l ccc c}
\hline
Channel & Sep.\ (dB) & $z$ & Det. & Reduction\\
\hline
Raw phase (32\,b)      & 21.0 & 7.8 & 84\% & $68\times$\\
Single quadrant (2\,b) & 18.5 & 6.6 & 87\% & $\rateredux\times$\\
Double quadrant (2\,b) & 1.8  & 0.7 & 5\%  & $\rateredux\times$\\
SOP $S_3$      & 6.0  & 2.3 & 37\% & $1\times$\\
SOP $S_2$      & 4.0  & 1.6 & 11\% & $1\times$\\
\hline
\end{tabular}
\end{table}

\subsection{Sensitivity versus level}\label{sec:res-vol}
\begin{figure}[!htb]\centering
 \includegraphics[width=\linewidth]{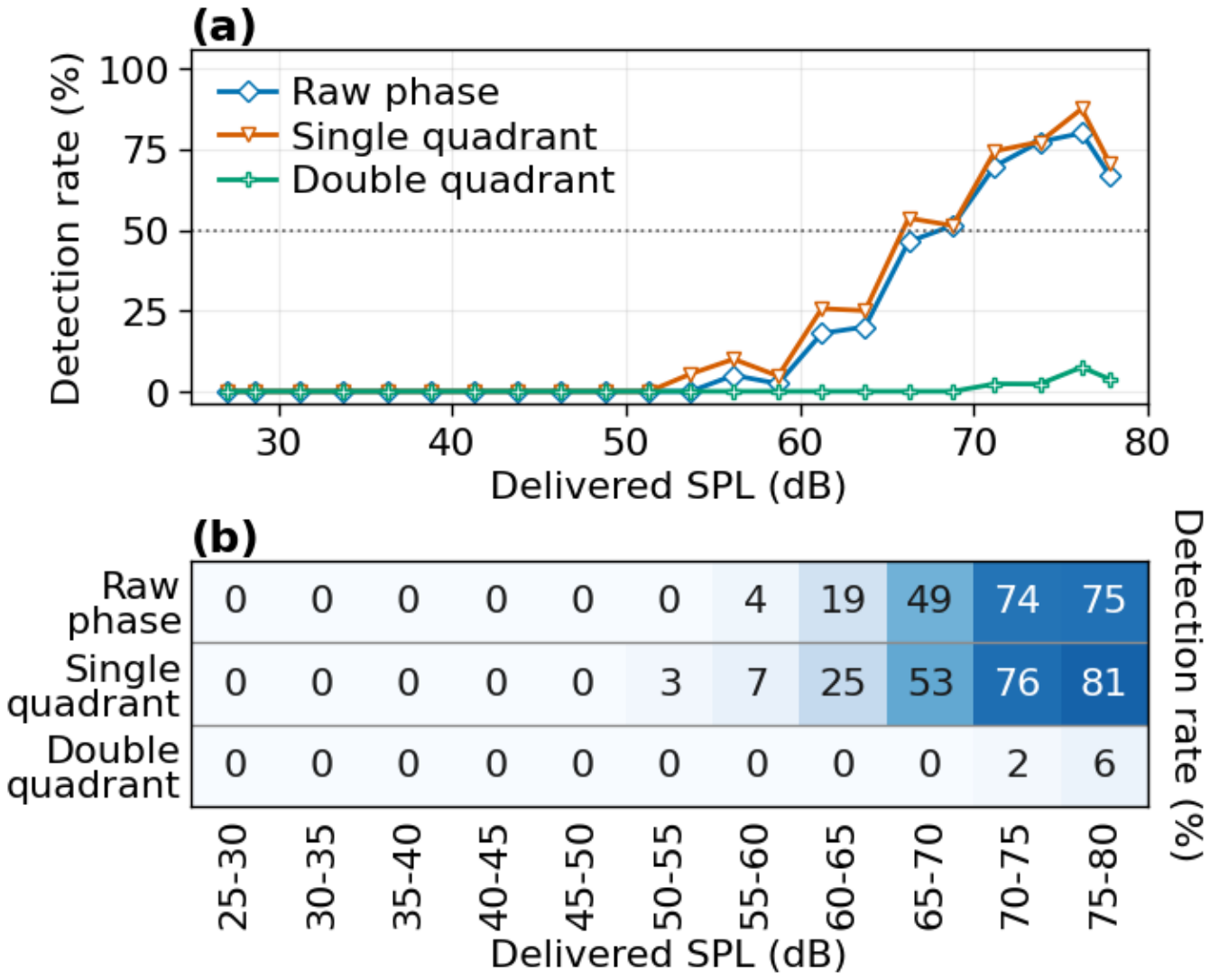}
  \caption{(a) Detection rate (\%) as a function of delivered SPL (dB) for the raw phase, single-quadrant and double-quadrant channels at a detection threshold of $z > 3$. (b) Detection rate binned in 5 dB SPL intervals.}

  \label{fig:knee}

\end{figure}

Fig.~\ref{fig:knee} and Table~\ref{tab:sens} report the volume sweep
(protocol of Sec.~\ref{sec:method}), each trial scored against silence
recorded within the same file, pooled across trials.
All channels show the same qualitative structure: a level-independent
floor, a knee, and a linear rise above it. For raw phase and
single quadrant, the fits agree closely (knees of 56.6 and
56.5\,dB\,SPL; slopes of 0.49 and 0.49\,dB/dB), the third experiment in
which the two channels prove equivalent. Single quadrant reaches 50\%
detection at 65.9\,dB\,SPL and raw phase at 68.1\,dB.  This gap arises from the null estimates. On identical windows, the paired separation difference is $-0.02$\,dB with the two channels correlating at 0.97, but the null standard deviation is smaller for the quadrant channel (1.62 against 1.87\,dB), so its $z$ runs higher at equal separation. Re-scoring the quadrant channel against the raw-phase null removes the difference in both $z$ and the 50\% crossing. The pooled detection rate does not reach 90\% at any delivered level, plateauing near 75--80\% because coupling differences smear the transition.
Individual trials do cross 90\%, near 71--72\,dB\,SPL, and
Table~\ref{tab:sens} reports these per-trial medians rather than a pooled crossing. The double-quadrant channel does not respond at any level: it has no fitted knee or slope, and Fig.~\ref{fig:knee}(b) shows
its detection rate reaching only 2--6\% in the loudest bins. The SOP channels respond well here
($S_2$ at 62.1\,dB\,SPL at 50\%, $S_3$ at 64.5\,dB, with $S_1$ again unresponsive), a session-dependent coupling effect discussed in
Sec.~\ref{sec:disc}.

Trial-to-trial spread is comparable across channels (standard deviation of the 50\%-crossing of 4.6--6.2\,dB for SOP and 3.7--3.8\,dB for the phase channels), and the step-level
character of this variability is quantified by the simulator fit of
Sec.~\ref{sec:res-sim}.

\begin{table}[!t]\centering
\caption{Sensitivity at 1350 Hz. SPL@90\% is a per-trial median, as the pooled curve does not cross 90\%.}
\label{tab:sens}
\footnotesize
\begin{tabular}{lcccc}
\hline
Channel & SPL@50\% & SPL@90\% & Knee & Slope\\
        & (dB) & (dB, trial med.) & (dB\,SPL) & (dB/dB)\\
\hline
Raw phase        & 68.1 & 72.5 & 56.6 & 0.49\\
Single quadrant  & 65.9 & 71.2 & 56.5 & 0.49\\
Double quadrant  & --   & --   & --   & --\\
SOP $S_2$        & 62.1 & 67.6 & 51.5 & 0.55\\
SOP $S_3$        & 64.5 & 68.8 & 54.3 & 0.61\\
\hline
\end{tabular}
\end{table}

\vspace{-5pt}

\subsection{Simulator}\label{sec:res-sim}
The simulator tests the readout mode, the phase-crossing mechanism behind the 2-bit channel, and whether a measurement-scaled configuration reproduces the volume sweep.

First, the hardware tracker quantizes the phase at the internal clock rate, before decimation. Under identical simulated conditions, the 2-bit channel reaches 13.5\,dB both when averaged over the decimation window and when sampled once per window (13.46 against 13.51\,dB). The two readout modes are indistinguishable, so it is the dither, and not the averaging, that enables the 2-bit channel.

Second, the physical dithering mechanism is validated by calibrating the raw-phase amplitude to radians. The tracker grid is measured at 100 counts per $\pi/2$ quadrant. At \SI{1350}{Hz}, the peak-to-peak tone excursion rises from \SI{0.139}{rad} at \SI{61}{dB}\,SPL to
\SI{0.418}{rad} at \SI{78}{dB}\,SPL. Extrapolating this trajectory places the first boundary crossing at \SIrange{90}{99}{dB}\,SPL, some \SIrange{12}{21}{dB} above the maximum level delivered in the volume sweep, so the acoustic tone never crosses a quadrant boundary itself. The phase noise is taken from the same local spectral floor used by the
detection metric. Integrated to the readout Nyquist, it measures
\SI{0.97}{rad}\,rms, generating approximately \num{2.1e3} quadrant crossings per second on silence. The readout reports the current quadrant level, not the number of crossings, once per output sample. The acoustic tone biases the timing of these continuous, noise-driven crossings, so the quantizer is
noise-dithered and the acoustic information is carried by crossing timing, not by phase amplitude.

\begin{figure}[htb]\centering \includegraphics[width=\columnwidth]{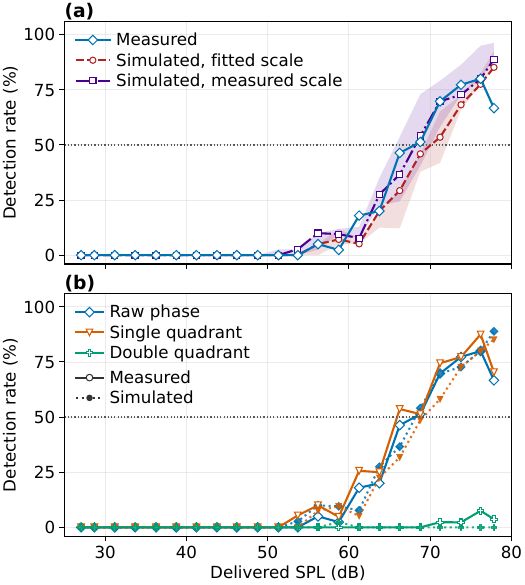}
\caption{Detection rate vs.\ delivered SPL at the $z>3$ threshold. (a) Measured raw phase (8 trials) against fitted-scale and measured-scale simulation; shaded bands are the min--max envelope over three simulator noise seeds, with lines showing one seed. The dip in the measured curve at the top bin lies within trial-to-trial scatter. (b) Measured and simulated (single seed) detection for the raw-phase, single-quadrant and double-quadrant channels.}

  \label{fig:sim}
 
\end{figure}

Third, configured with these quantities (excursion amplitude, noise floor, and the fitted coupling spread), the simulator reproduces the raw-phase
volume response of Fig.~\ref{fig:sim}. It predicts a three-seed mean \SI{50}{\percent} detection crossing at \SI{68.0}{dB}\,SPL against
\SI{68.1}{dB}\,SPL measured. The simulated single-quadrant channel crosses \SI{50}{\percent} within \SI{1}{dB} of simulated raw phase, matching the equivalence measured on the bench. It also predicts the
double-quadrant tracker's null result, \SI{2.4}{\percent} simulated
detection against the \SI{6}{\percent} measured in the top bin of
Fig.~\ref{fig:knee}(b). Because noise-driven boundary crossings occur singly, alternating in direction, the two-consecutive-same-direction rule discards these crossings. This removes the dither, and the simulated double-quadrant model remains null even when driven at a full $\pi/2$ excursion.

Finally, two residuals bound the simulation's accuracy. First, the predicted slope above the knee (\SI{0.67}{dB/dB}) exceeds the measured \SI{0.49}{dB/dB}, even under free fitting. Second, anchoring the excursion calibration at the \SI{69}{dB} bin instead of the top bin shifts the predicted curve by \SI{3.4}{dB}. Separately, retaining a simulated laser random-walk phase introduces $1/f^{2}$ noise approximately \SI{30}{dB} above the measured jitter floor, and no channel detects at any level. This confirms the phase channel is viable only as the CPE residual, a point taken up in Sec.~\ref{sec:disc}.

\section{Discussion}\label{sec:disc}
The central result is that the 2-bit single-quadrant tracker performs on par with full-resolution raw phase across three independent experiments. This equivalence is delivered while streaming \rateredux$\times$ less data than the full SOP snapshot and $16\times$ less than raw phase. For a sensing modality predicated on reusing existing telecommunications infrastructure, continuous monitoring is only practical if the data it produces is reduced by a margin of this order. Phase-noise dithering enables this reduction because the acoustic tone never crosses a quadrant boundary itself. Rather, it biases the timing of crossings the noise is already making. This works because the phase noise is comparable in size to the quadrant step, and not because of any averaging gain. Though on-fabric Stokes computation would narrow the \rateredux$\times$ SOP ratio, two bits per sample suffice, since the signal rides on crossing timing, not on phase amplitude. 

The double-quadrant tracker is the control experiment for the dithering mechanism. Its hysteresis discards isolated, alternating phase slips. Because the tone modulates the timing of noise-induced crossings instead of making crossings of its own, that
rule strips the signal from the channel: the tracker is insensitive as it removes the dither. Separately, the SOP channels' standing relative to phase proved session-dependent: weak in the benchmark and sweep
sessions, yet among the most sensitive channels in the volume sweep.
This matches the spatial and coupling dependencies reported
at low frequencies over deployed fiber
\cite{andrenacci_comparison_2024}, here observed in the audio band.

The volume sweep isolates the operating regime of the phase channels.
Below a knee near 57\,dB\,SPL, the response is floor-limited. Above this and before saturation, separation rises at roughly
0.5\,dB/dB, reflecting the nonlinear acoustic-to-strain transduction of
an air-coupled, jacketed, coiled fiber. Above roughly 70\,dB\,SPL, separation decouples from delivered level in the frequency sweep ($|r|\le0.15$ across its 14\,dB span), while pooled detection in the volume sweep continues to rise toward its plateau because the coupling spread smears the transition. Within the responsive
window, the single-quadrant channel functions as a
presence-and-frequency detector, reaching 50\% detection near
66--68\,dB\,SPL. Magnitude estimation within this dynamic range remains
a pathway for future work.

The ceiling is the logging rate, set deliberately by the bridge limits (Sec.~\ref{sec:setup}). Detection persists to the highest tone tested, \SI{7.5}{kHz}, with no roll-off approaching the
\SI{7.63}{kHz} readout Nyquist. The fiber is unlikely to be the limit, since DAS shows silica transduces well into the ultrasonic \cite{he_optical_2021,masoudi_contributed_2016}. Raising the ceiling is therefore a matter of data transport across the FPGA-to-CPU and CPU-to-PC bridges
(Sec.~\ref{sec:transceiver}), and the small size of the 2-bit channel makes a higher logging rate affordable. In a deployed system, the useful band would depend on how strongly those frequencies couple into the fiber.

Finally, three limits bound the physical implementation of this technique. First, the phase channel is viable here because one laser serves as both transmitter and local oscillator, so its phase noise cancels. With two
independent lasers, as in intradyne systems, slow frequency drift is removed by a dedicated frequency-offset estimation block, but the fast
phase noise is uncorrelated and does not cancel. This noise sets a sensitivity floor, as it also does in DAS \cite{he_optical_2021}.
Measuring this floor requires a two-laser experiment. Second, the detection methodology matters. Peak-to-floor statistics carry a noise-only expectation of ${\sim}7$\,dB, and without a matched-null baseline, an extreme-value sensitivity figure overstates sensitivity
in our own earlier data by 15--24\,dB relative to the 50\%-detection crossing. Third, the SPL reference is an uncalibrated microphone (Sec.~\ref{sec:setup}), so the knee and crossing figures locate the response on a relative scale, and comparison with other systems requires an absolute calibration.
\section{Conclusion}\label{sec:conc}
Carrier-phase-quadrant tracking, a 2-bit readout of the CPE stage of a coherent transceiver, has been introduced as an acoustic sensing channel.
Three independent experiments show that its performance matches full-resolution raw phase. It gives equal separation above a characterized noise null at a benchmark tone, equal detection across a 75-tone sweep up to the readout Nyquist, and a shared sensitivity knee near 57\,dB\,SPL with 50\% detection at 66--68\,dB\,SPL. The equivalence is delivered with $16\times$ less data than raw phase and \rateredux$\times$ less data than the full SOP tap snapshot.
Phase-noise dithering enables this reduction. The tone never crosses a quadrant boundary itself, but rides on the crossings that phase noise is making. The quadrant step and the phase noise are comparable in size, so the quantizer is exercised continuously and the tone need only bias the timing. A simulation model whose scale is set by measured quantities reproduces all three carrier-phase channels, including the null of the double-quadrant variant. 

Four directions follow for future work. Raising the internal logging rate would test whether the fiber's ultrasonic reach is accessible through the DSP channels. Magnitude estimation between the knee and saturation region would extend the channel beyond presence-and-frequency detection. A two-laser measurement would be needed to establish intradyne operation, where the logged phase is no longer a self-homodyne estimator residual. Deployment on
installed fiber would test the technique at field lengths and under realistic mechanical coupling.

\bibliographystyle{IEEEtran}
\bibliography{refs}
\end{document}